# CROWS: A Multilingual Speech Corpus and a Curation Framework for Adversarially Incentivized Crowdsourcing

*Yash Vyas*
Poseidon AI, Palo Alto, USA
yash@psdn.ai

***Abstract*—CROWS (CRowdsourced Open World Speech) is a multilingual speech dataset encompassing 16 languages, accompanied by a curation framework designed to characterize how rewards-based prompt reading affects large-scale multilingual speech quality. The public release contains roughly 821k utterances (about 8k hours of audio) from approximately 46k distinct contributor profiles, curated from an initial pool of 5.47M utterances under contributor-granted usage rights. Rewards-driven crowdsourced data collection enables rapid acquisition of audio from long-tail speaker populations, diverse accents and dialects, varied recording devices, and broad prompt-reading sets. However, it also introduces adversarial behaviors such as off-target content, inattentive readings, and high-fidelity synthetic speech. We release an audit-friendly and curated dataset with empirical analyses showing how incentive structures have shaped the underlying data distribution. Our curation pipeline shows that language verification accounts for a loss of about 27% in usable yield before content alignment. We show that contributor-profile-level activity patterns predict human-perceived failures more effectively than utterance-level features alone. Each audio file in our dataset includes provenance metadata, preprocessing and quality scores, benchmark splits, and aggregate exclusion rates. We hope that, taken together, these resources position CROWS[1] as a key benchmark for multilingual ASR, synthetic audio detection, provenance-aware learning, and for analyzing the impact of incentivized speech collection.**

## I. Introduction

Multilingual speech datasets underpin automatic speech recognition (ASR), language identification (LID), speaker modeling, and synthetic-speech research [1]–[8]. Existing corpora usually come from volunteers, harvested public media, or managed sessions, trading off scale, usage-rights clarity, and exposure to real collection noise [9]–[12]. Rewards-based crowdsourcing paradigms in which contributors are instructed to read predefined prompts enable rapid sampling from heavy-tailed distributions of linguistic content, speaker characteristics, accents, recording devices, and prompt types, while preserving ecologically valid conditions such as real microphones, native accent variability, heterogeneous file formats, and authentic recording environments.

[1] Dataset and code are publicly available at https://hf.co/datasets/psdn-ai/CROWS-multilingual and https://github.com/psdn-ai/CROWS-multilingual, respectively.

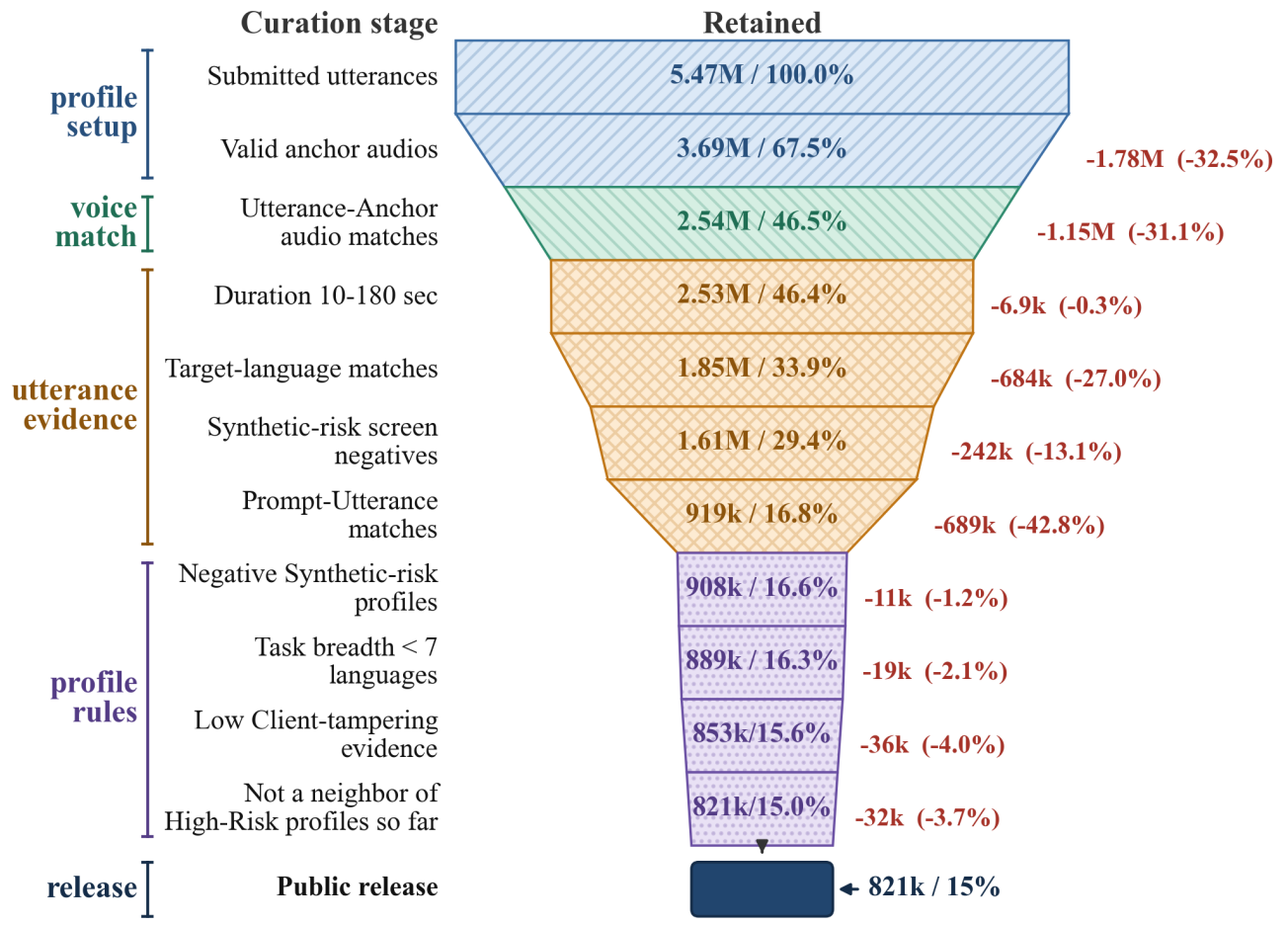

Fig. 1. **Our multi-level curation removes most submissions before release.** The funnel reports utterances retained after each gate while the red labels show incremental removals and relative proportions. The public dataset retains about 821k (821,000) utterances, or 15% of the 5.47M (5.47 million) submitted utterances.

An incentive structure which combines a fixed base reward per utterance with a larger bonus reward contingent upon data-acceptance maintains collection momentum, increases submission volume and encourages contributors to provide high-quality submissions. Increased submission volumes enable crowdsourcing pipelines to rapidly and comprehensively cover the long-tail regions of the data distribution. However, because both rewards depend on passing some form of an acceptance filter rather than faithfully matching the target content, we observe that such an incentive mechanism can systematically favor quantity over fidelity. Consequently, contributors are subjected to incentives that can prioritize maximal throughput, which may manifest in the form of utterances produced in non-target languages, partially read prompts, and high-fidelity text-to-speech (TTS) output misrepresented as human-generated speech.

Publicly released speech corpora almost never spell out such an incentive-driven feedback loop, and detectors built to flag synthetic speech show poor robustness and struggle to generalize reliably when pushed into new, real-world domains [13]. CROWS therefore treats incentive pressure as a measured property of the dataset.

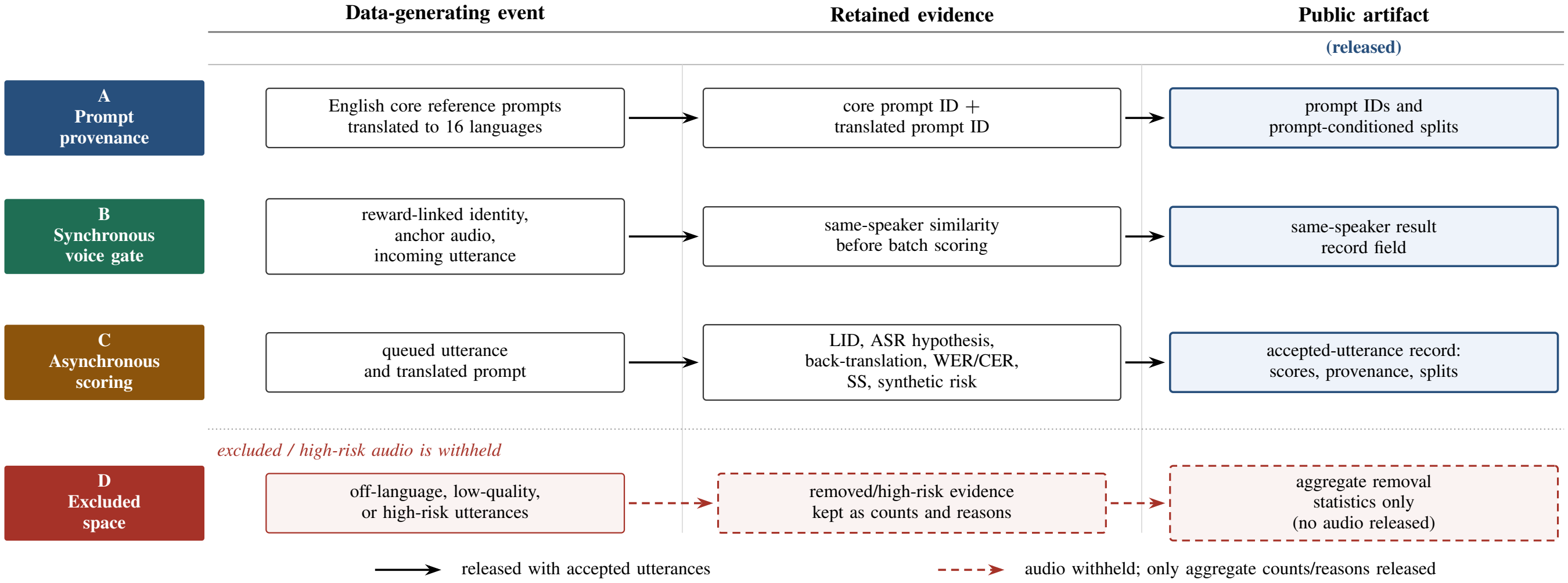

Fig. 2. **Accepted utterances carry an auditable evidence ledger into the public release, while excluded audio is withheld and represented only by aggregate counts.** Each row (A–C, accepted path; D, excluded space) maps a data-generating event to the evidence retained and the public artifact it supports. Solid arrows and the tinted *Public artifact* column mark fields released with every accepted utterance–prompt IDs and splits, the same-speaker result, and the accepted-utterance record of scores and provenance. Row D is dashed and red: removed or high-risk files never enter the public speech release, and only aggregate removal counts and reasons are published to measure the excluded space.

We refer to an *anchor audio* as the voice fingerprint of a contributor and record it once per contributor. An *utterance* is a spoken contribution submitted by any contributor. A *contributor-profile* is the rewards-related identity that stores the *anchor audio* of a contributor and links it to all *utterances* submitted by the contributor. In this paper, we pursue two primary goals. **First, we release a well-curated 16-language speech dataset collected via incentive-based crowdsourced prompt reading. Second, we recast dataset curation as an evaluation framework that, using human judgments as a reference, measures how well utterance level and contributor-profile level evidence identifies incentive-driven failures.** This work offers clearly documented usage permissions, meaningful coverage for Urdu, Vietnamese, and Indonesian, a transparent description of situations where strict filtering criteria lead to data scarcity for languages like Marathi and Japanese, and quality metrics for accepted utterances together with overall statistics on excluded data.

We make three main contributions. We model rewards-driven, crowdsourced multilingual speech collection as *adversarially incentivized data acquisition*, where contributors strategically adapt to a live acceptance filter. Under this framework, we demonstrate that violations of language requirements can substantially reduce the proportion of practically usable data, even when collection volumes are high and human review is employed. Second, we evaluate whether repeated contributor-profile level evidence improves filtering with a blinded human annotation experiment in all 16 languages. Third, we release the accepted subset and its audit metadata to the public.

## II. Related Work and Gap

Most existing multilingual speech datasets tend to sidestep the challenge of rewards-driven adversarial data collection, instead of explicitly evaluating its impact. Volunteer-based datasets such as Common Voice deliberately remove financial incentives, and therefore they neither display nor capture adversarial behavior driven by rewards [1], [14]. Datasets that achieve scale through scraping or third-party audio sources face a spectrum of licensing and consent issues, from unresolved to fully public-domain. Examples include GigaSpeech 2 (YouTube crawling), MMS (readings of religious texts), and, under more permissive licenses, VoxPopuli and Multilingual LibriSpeech. They also tend to treat leftover transcription errors as pipeline noise to be removed, rather than as an inherent characteristic to be explicitly evaluated [2], [6], [7], [15]. Managed or benchmark-oriented resources such as FLEURS improve comparability but cannot cheaply cover the heavy tail of speakers, devices, accents, and repeated sessions [5]. No existing framework adequately captures contributor behavior when each accepted utterance is rewarded, which is precisely the setting CROWS is designed to evaluate.

Paid-crowdsourcing quality control has long studied crowdworker reliability and incentive design [16]–[18]. The closest such work models *annotator* reliability for label aggregation: the same item is labeled redundantly and worker quality is recovered from inter-annotator agreement [18]. Speech collection is instead a *generation* task with no redundant ground truth for a given audio recording. Each utterance is unique, so majority-vote and agreement-based spam defenses do not apply. The adversarial action is content fabrication, including high-fidelity synthetic speech, which did not exist when those methods were developed, rather than label noise.

Synthetic-speech benchmarks answer a different question. ASVspoof, SpoofCeleb, and SpeechFake provide essential generated examples [8], [19], [20], yet benchmark designers create those examples by design; they do not measure synthetic contamination introduced by reward-driven contributors during human-voice collection. Audio-data audits identify documentation gaps, bias, off-topic samples, and label errors after publication [9]–[11], [21], but post hoc audits cannot reconstruct rejected utterances or contributor patterns if the collection never logged them. Synthetic speech detectors also degrade on unseen generators [13], so an off-the-shelf classifier cannot solve the incentive problem alone.

**The missing measurement is a corpus paired with rejection evidence that explains how rewards and incentives changed the data.** We are not aware of a public speech resource that makes a contributor's incentive an explicit collection condition. CROWS reports the generating process, not only the surviving audio: accepted-utterance scores are released with the curated subset, while contributor-profile level removals and rejection reasons are reported in aggregate. The contamination is *endogenous*: synthetic audio came from adversaries trying to bypass a live filter for rewards, unlike the curated examples in ASVspoof, SpoofCeleb, or SpeechFake. The adversarial unit is the repeated contributor identity rather than the isolated utterance, and aggregate rejection statistics measure the rejected portion that post hoc audits cannot reconstruct.

## III. Problem Setting

Let the target language be $\ell$, a scripted prompt be $p$, and a contributor-profile be $c$. An utterance is represented by $u_{c,\ell,p}$, when it is created by the speaker associated with the profile $c$ meant to be reading prompt $p$ in language $\ell$. $u_{c,\ell,p}$ is considered *faithful* when it contains a genuine human speaker associated with profile $c$ who reads prompt $p$ in the intended language $\ell$. Under a per-utterance incentive policy, the reward $R(u)$ for a submitted utterance $u_{c,\ell,p}$ has two additive parts: a base reward, $r_s$, for submitting and a larger bonus, $r_a$, awarded only after the utterance passes acceptance the filter $F$:

$$R(u_{c,\ell,p}) = r_s + r_a \, \mathbf{1}[F(u_{c,\ell,p}) = \text{accept}], r_a > r_s \geq 0. \tag{1}$$

The acceptance filter, $F$, is the automated curation pipeline (Sec. V) that approximates faithfulness from observable signals. Neither term of the equation depends on the faithfulness of the utterances and because the bonus $r_a$ dominates, a volume-maximizing contributor is rewarded for maximizing the count of utterances, not the faithful count. This is exploitable whenever $F$ and the true constraint- faithful $u_{c,\ell,p}$ - disagree. The filtering problem therefore only estimates whether $u_{c,\ell,p}$ satisfies four key fidelity constraints: **target-language match, prompt-utterance alignment, low utterance level synthetic speech risk, and high contributor-profile level integrity**. The collection-time scorer targets these constraints only partially. Duration bounds based on the fastest speed on the smallest prompt and slowest speed on the longest prompt first determine whether an utterance is analyzable. LID provides evidence for target-language match; ASR, translation, the semantic score (SS; a standardized $[0, 1]$ similarity score between sentence embeddings), WER, and CER provide transcript-derived evidence for prompt-utterance alignment. Synthetic-risk scoring provides evidence for speech authenticity isolated at the utterance level, while a match between an utterance and the anchor audio provides evidence for the consistency of the voice profile of the contributor. We also preserve indications of tampering on the client side of our data collection system through the use of third-party web applications during data collection. These signals are proxies rather than ground-truth labels, and we retain metadata to measure residual failure modes at corpus scale.

This framing separates utterance level failures, contributor-profile integrity risk, and measurement error in the automatic instruments. The results of our multi-level data curation funnel are shown in Fig. 1. **The key insight is that some non-compliance is more detectable after aggregating evidence at the contributor-profile level: repeated detector failures, suspicious task breadth, client-tampering evidence, and unusually close acoustical similarity to users from the high-risk synthetic pool carry information that isolated utterance scores miss.**

## IV. Collection Trace

The collection trace contains scripted prompt readings across Arabic, English, French, German, Hindi, Indonesian, Japanese, Korean, Mandarin Chinese, Marathi, Portuguese, Russian, Spanish, Turkish, Urdu, and Vietnamese. Contributors submitted utterances over several days, giving the logs enough repeated submission patterns to measure incentive-driven failure modes. We generated *core reference prompts* in English and used Google Translate to create *translated reference prompts* in the remaining 15 non-English languages [22]. All *translated reference prompts* are also back-translated into English for downstream evaluations. Panel A of Fig. 2 shows the prompt-provenance lane: the collection interface serves a contributor, $c$, a new *translated reference prompt, p,* in language $l$. The release keeps both prompt identifiers for prompt-disjoint splits.

Panels B and C of Fig. 2 separate contributor-profile creation from per-utterance scoring. The system requires each contributor to create a profile and save an *anchor audio* on enrollment that is used to verify voice consistency of all utterances of that profile. Voice consistency logic encodes every utterance and compares it with the cached embedding of the *anchor audio*. Embeddings are generated using SpeechBrain ECAPA-TDNN VoxCeleb, and a voice match requires a similarity score of at least $0.3$ on $[-1, 1]$ [23]–[25]. The data collection server measures voice consistency synchronously, before running batch processes that calculate duration, identify language, run ASR and translation, determine WER/CER/SS, and perform synthetic speech inference. We use Whisper large-v2 [26] via OpenAI's external API [27] to transcribe each utterance in the target language, and refer to the ASR output as the *target-language hypothesis transcript*. Google Translate back-translates the *target-language hypothesis transcript* into an *English hypothesis transcript* [22]. SS compares the *English* *hypothesis transcript* with the corresponding *back-translated reference prompt* using 384-dimensional embeddings [28]. WER/CER is computed after normalizing the reference and hypothesis transcripts using Unicode NFC and FST normalization. We treat collection-time scores as alignment heuristics, not ground truth.

Multi-stage scoring risks cascading errors: one transcription mistake can distort back-translation, inflate WER/CER or reduce SS, and reject a correct rendering. We mitigate this by recording component-level outputs and later reviewing language, synthetic risk, and consistency with human annotations. Prompt translations and normalization rules are language-specific, and ASR, back-translation, and synthetic-risk scores may also vary mildly by language because model error rates, translations, and detector calibration are not uniform across languages. However, the pipeline uses the same scoring architecture, logged score fields, voice-check procedure, thresholds, and contributor-level rules across languages, so cross language comparisons share a common measurement path with language-specific components rather than fully language-invariant instruments.

The prompt design also creates a useful evaluation structure. A core reference prompt maps to translated prompts in multiple languages, and many contributors read the same translated prompt, so prompt identities recur across contributors and align across languages through their shared English core prompt. This near-parallel inventory supports prompt-disjoint ASR splits, repeated-prompt speaker comparisons, and cross-language prompt-alignment audits. Because repeated prompts can invite memorization, benchmark splits preserve core and translated prompt identifiers.

## V. Filtering Evidence

Table II gives the cumulative curation funnel, and Fig. 1 visualizes the same release boundary. The evidence stream starts with submitted utterances, checks whether the collection profile has a valid anchor audio, verifies same-speaker similarity to that anchor, applies duration bounds, verifies the requested language, applies the synthetic-risk screen, and applies the transcript-quality rule. The valid-anchor row measures collection overhead: profiles without a usable enrollment recording cannot support same-speaker checks, but that failure need not indicate adversarial behavior. The anchor-match row marks a boundary for voice consistency: it may signal that the audio was reused by an incorrect speaker or that voice conversion occurred. However, it can just as easily result from recording conditions or threshold inaccuracies. Therefore, we interpret it as grounds for exclusion, not as definitive evidence of intent. Contributor-profile filters exclude profiles with repeated synthetic-risk flags, overly broad task coverage (7+ of 16 languages), signs of client tampering, or acoustic proximity to high-risk profiles, since TTS or adversarial voice signatures often cluster closely. Profiles enter the synthetic-risk pool if over 30% of scored utterances are flagged positive, if utterances span unusually many languages, or if there are strong signs of client-side tampering. We compute a representative 192-dimensional SpeechBrain ECAPA embedding per contributor and expand synthetic-risk profiles by breadth-first search over nearest neighbors, using minimum cosine similarity thresholds of 0.9 for first degree neighbors and 0.95 for 2+ degree neighbors [23]–[25].

TABLE I
**Off-language flag rates concentrate at the language level.** Highest and lowest instrument-defined flag rates among duration-valid, anchor-matched utterances.

| Highest | Rate | Lowest | Rate |
| --- | --- | --- | --- |
| Marathi | 61.5% | Mandarin Chinese | 6.9% |
| English | 48.3% | Vietnamese | 6.6% |
| Portuguese | 40.8% | Russian | 3.9% |
| Turkish | 38.3% | Hindi | 3.8% |

Reported rates are LID flag rates, not confirmed prevalence. Acoustically similar or confusable languages were grouped before reporting. We hypothesize that unnatural reading pace and limited training data lead detectors to misclassify Marathi and Turkish, while accented reading likely drives high off-language flags in widely spoken languages like English.

The ordering matters. Anchor-audio checks separate profile consistency from utterance quality before batch metrics run. Duration bounds identify utterances that cannot support reliable speech analysis. LID tests whether an utterance belongs to the requested language before transcript-quality metrics can be interpreted. Synthetic-risk screening first gates utterances at a fixed operating point, then aggregates contributor profiles; acoustic proximity to high-risk profiles indicates whether contributors resemble those already in the synthetic-risk pool. Layered evidence keeps collection overhead, utterance validity, language compliance, content alignment, and contributor-profile risk analytically separable.

### *A. Language verification remains a major filter*

After anchor audio and duration filtering, automated language identification excludes about 684k utterances, leaving 73% of anchor-matched, duration-valid utterances in the target language. Our multi-model LID ensemble combines a SpeechBrain Lang-ID-VoxLingua107-ecapa model, Whisper base model, Google Language detector and the 1,024-language MMS LID model with consensus voting, confidence weights, and confusable-language grouping [3], [7], [22], [24], [26]. These components are individually strong on standard benchmarks. Our human-reviewed group agrees with the majority or adjudicated language-compliance labels in more than 80% of utterances. Table I shows that off-language flag rates vary sharply by language, so the aggregate language-filter loss should not be read as a uniform multilingual penalty.

We treat the ensemble as a strong but imperfect measurement instrument. English is especially informative since it is high-volume, yet 48.3% of its duration-valid, anchor-matched utterances fail target-language verification. That pattern supports the incentive reading: large queues can attract volume-maximizing contributors even when their spoken language or manner of speech is garbled or heavily accented. For lower-coverage languages such as Marathi, LID uncertainty is greater because low-quality readings make it difficult to distinguish

TABLE II
**CURATION FUNNEL FROM SUBMITTED TO RELEASED UTTERANCES.**

| Stage | Utterances | Profiles | Hours | Utt.% |
|---|---|---|---|---|
| Submitted utterances | 5.46M | 180.5k | - | 100.0 |
| *Entry and voice anchor* | | | | |
| Valid anchor audios | 3.69M | 143.4k | - | 67.5 |
| Utterance-Anchor audio matches | 2.54M | 99.9k | 37.6k | 46.5 |
| *Utterance-level evidence* | | | | |
| Duration 10–180 sec | 2.53M | 98.8k | 23.6k | 46.4 |
| Target-language matches | 1.85M | 89.3k | 16.8k | 33.9 |
| Synthetic-risk screen negatives | 1.61M | 75.0k | 14.7k | 29.4 |
| Prompt-Utterance matches | 919k | 54.2k | 9.1k | 16.8 |
| *Contributor-profile exclusions* | | | | |
| Negative Synthetic-risk profiles. | 908k | 52.5k | 9.0k | 16.6 |
| Task breadth $< 7$ languages | 889k | 52.3k | 8.8k | 16.3 |
| Low Client-tampering evidence | 853k | 49.2k | 8.4k | 15.6 |
| Not a neighbor of High-Risk profiles so far | 821k | 46k | 8.2k | 15 |

Cumulative counts of surviving utterances, contributor-profiles, and hours after each gate, in application order. Each stage is conditioned on all preceding gates, so row-to-row differences are not marginal rejection rates. Rows from the synthetic-risk screen onward reflect instrument-defined screens, and the final row applies contributor-profile exclusions ending at acoustically adjacent neighbor expansion. Duration metrics are calculated only after the utterance matches with anchor audio.

genuine off-language utterances from false rejections. Our human annotation experiment, covering a sample of data from 16 languages, cannot be used to resolve what happens in the most low-resource cases; we therefore present those cases as variability in instrument outputs rather than as verified, language-specific contributor behavior. Human review often removes off-language audio, but corpora rarely report gate-level attrition. Using logged curation decisions, we quantify this loss and show language non-compliance can limit data before ASR quality does. Of 2.53M utterances passing anchor, speaker-consistency, and duration gates, automated language ID flagged 684k (27%) and retained 1.85M (73%). Because language verification comes before WER, CER, and semantic-alignment scoring, this attrition precedes transcript-quality evaluation. These counts represent instrument-defined flags rather than verified off-language prevalence.

After a baseline synthetic-risk screening, we filter transcript alignment with $(\mathrm{WER} \leq 0.3 \vee \mathrm{CER} \leq 0.2) \wedge (\mathrm{SS} \geq 0.9)$, reducing 1.61M utterances to 919k. The final public release excludes 98k additional utterances based on contributor profiles, so the 15% release share reflects the overlap of voice consistency, valid duration, language compliance, synthetic-risk evidence, transcript alignment, and profile-based risk controls.

## *B. Contributor-profile level evidence strengthens utterance screening*

Synthetic-speech screening is the most difficult constraint to verify, so we treat it as bounded evidence, not a definitive label. The same screen drives the utterance-level gate in Table II and the profile-level aggregation below; it is collection evidence, not a general-purpose detector or proof of synthesis.

Because single-utterance scores can fail under distribution shift, we aggregate at the contributor level. At the stated operating point, the utterance-level screen removes about 242k files; the final funnel removes 11k more from profiles where $> 30\%$ of scored utterances are synthetic-risk positives. Task-breadth and client-tampering exclusions remove another 55k, and acoustic neighbor expansion removes 32k. These counts reflect detector operating points and do not estimate synthetic-speech prevalence.

## *C. Human Annotation Experiment*

The human annotation experiment is a prespecified measurement study, not a generic quality review. It defines three estimands. (1) The *release-quality sample* measures the quality of accepted utterances: for each human-reviewed language, we sample accepted utterances stratified by alignment-score range, duration, prompt family, and contributor-activity bin, and weight by inverse selection probability. (2) The *gate-diagnostic sample* over-samples language-filter failures, transcript-quality failures, synthetic-risk positives, contributor-neighbor removals, and near-threshold cases for error analysis, not prevalence. (3) The *contributor-consistency sample* tests whether using profile rules (vs utterance-only screening) improves reliability by comparing repeated utterances from flagged contributors and volume-matched controls. The protocol pre-freezes languages, sampling frames, random seeds, label definitions, instructions, exclusion rules, and adjudication rules before annotation. We run the experiment by sampling about 450 utterances per language.

An *annotation item* consists of one utterance plus the metadata needed for the target label. Each item is labeled by three independent annotators per language, blinded to detector scores, contributor-profile status, stratum, hypothesis transcript, and release decisions. Annotators must be fluent in the target language, independent of system design and dataset curation, credentialed, appropriately paid, and must pass *sentinel items* (hidden checks with known or independently adjudicated outcomes). The interface shows the target language, a translated reference prompt, and the utterance audio; for same-profile items it also plays an anchor voice sample. Annotators judge speech presence, intelligibility, language match, prompt adherence, profile-identity consistency, recording issues, synthetic-speech artifacts, and overall release suitability, with an “uncertain” option. A positive artifact label indicates perceived cues of generated/converted speech; a negative label indicates no audible cues, not proof of human origin. In primary estimates we treat uncertain acceptability as non-acceptable, report sensitivity analyses excluding uncertain labels, and adjudicate no-majority cases and disagreements with automated gates.

The majority ($\geq 2$ annotators) or adjudicated verdict forms the *human reference*. The protocol reports label prevalence, raw agreement, Fleiss’ $\kappa$, Krippendorff’s $\alpha$ when labels are uncertain or missing, and Cohen’s $\kappa$ for auto–human comparisons [29]–[32]. For each gate and human-reviewed language, evaluation logs include accuracy and release-quality estimates; contributor-profile comparisons use resampling. Table III is diagnostic, not a population-prevalence estimate.

TABLE III
**Agreement and Cohen's $\kappa$ against adjudicated human labels** with and without contributor-level rules applied after the utterance-level screen.

| Decision rule | Utt | profiles | Agree. | $\kappa$ |
| --- | --- | --- | --- | --- |
| Utterance-level screen only | 7,530 | 740 | 88.8% | 0.3 |
| + Contributor-level rules | 7,530 | 740 | **94.5%** | **0.5** |

The sample is fixed across rows and spans all 16 languages. Because the panel is enriched with flagged profiles and volume-matched controls, values are sample-conditional and do not reflect corpus prevalence or field precision/recall. Contributor-level rules increase agreement with human adjudication on this enriched diagnostic panel.

To make annotations auditable, we report every denominator that can affect an estimate: sampled and playable items, uncertain labels, cases without a majority verdict, and adjudicated cases. To assess intra-profile consistency, we include the anchor voice because the submitted utterance alone is insufficient. For synthetic-speech artifacts, annotators judge whether they hear cues of synthesis or conversion, not whether the audio is definitively human, avoiding overclaiming what listening can establish.

## VI. Dataset

The release subset remains multilingual but imbalanced after curation. Table IV reports both the submitted distribution and the accepted release distribution by language, making visible how the curation process changes the corpus composition. English is the largest accepted subset, with 252k utterances and 2.5k hours, followed by Indonesian, Vietnamese, and Russian. Together, English and Indonesian account for 52% of accepted utterances and 4.3k accepted hours. In contrast, Japanese and Marathi retain only small accepted subsets and should be used cautiously for aggregate benchmarking.

These shifts should not be interpreted as language prevalence in the source population. They reflect uneven participation, language-compliance rates, transcript-quality thresholds, and contributor-profile filtering. We therefore expose language, prompt, profile, and curation metadata so users can stratify or restrict analyses when comparing systems across languages.

The release keeps WER, CER, and SS as diagnostics and supports ASR evaluation on prompt-disjoint splits. Diagnostics on English core reference prompts show paragraph-length prompts with mean and median lengths near 82 tokens, no near-duplicate scripts, a moving-average type-token ratio (MATTR) of 0.86 with a 50-token window, and character-bigram coverage of 0.81. However, prompt diversity remains limited by concentration in common openings and vocabulary: the top ten two-token opening phrases cover 92.3% of base English scripts, and the top 500 normalized tokens account for 89.1% of token occurrences. This concentration limits topical and lexical variety in the prompt inventory and should be considered when interpreting benchmark generalization.

Differences in contributor profiles are handled separately from differences in prompts. Voice embeddings make it possible to create data splits that are not alike. These embeddings are used to construct the splits, but are not themselves part of the public metadata. Accepted speech is distributed through Hugging Face Datasets [33], with a versioned dataset card and per-language configurations. In addition to audio, the release provides quality metadata and curation that support transparent filtering, reproducible dataset configurations, and downstream analysis. The dataset card documents the collection procedure, contributor consent, release terms, curation thresholds, and known limitations. All participants provided explicit informed consent prior to data collection. Contributors were fully informed about the purpose of the recording, how the audio would be stored and potential downstream AI applications. All released speech is distributed under CC BY-NC 4.0 terms.

TABLE IV
**Collected and accepted corpus by language.** Utterance distribution before curation and corpus statistics after curation.

| | Collected | | Accepted | | | | |
| --- | --- | --- | --- | --- | --- | --- | --- |
| Language | Utterances | Utt.% | Utterances | Utt.% | Hours | Prompts⋆ | Profiles† |
| English | 1,728,718 | 31.62 | 252,289 | 30.72 | 2,549 | 3,997 | 25,874 |
| Indonesian | 580,375 | 10.62 | 177,867 | 21.66 | 1,808 | 3,977 | 8,116 |
| Vietnamese | 482,993 | 8.84 | 84,752 | 10.32 | 767 | 3,670 | 4,039 |
| Russian | 238,444 | 4.36 | 69,849 | 8.50 | 574 | 3,972 | 3,380 |
| Spanish | 289,523 | 5.30 | 41,704 | 5.08 | 479 | 3,927 | 3,612 |
| Urdu | 237,938 | 4.35 | 38,250 | 4.66 | 455 | 3,959 | 2,765 |
| Hindi | 287,088 | 5.25 | 27,132 | 3.30 | 343 | 3,756 | 3,036 |
| Chinese | 243,752 | 4.46 | 25,159 | 3.06 | 221 | 3,034 | 2,298 |
| Portuguese | 197,294 | 3.61 | 21,540 | 2.62 | 230 | 3,930 | 2,127 |
| Korean | 246,168 | 4.50 | 21,009 | 2.56 | 164 | 1,819 | 2,097 |
| German | 218,249 | 3.99 | 18,444 | 2.25 | 187 | 3,881 | 1,640 |
| French | 219,600 | 4.02 | 16,992 | 2.07 | 164 | 3,862 | 1,487 |
| Arabic | 146,370 | 2.68 | 14,236 | 1.73 | 154 | 3,667 | 1,050 |
| Turkish | 113,671 | 2.08 | 10,599 | 1.29 | 93.5 | 3,331 | 802 |
| Japanese | 116,962 | 2.14 | 1,274 | 0.16 | 14.4 | 856 | 365 |
| Marathi | 119,185 | 2.18 | 265 | 0.03 | 3.4 | 247 | 119 |
| **Total** | **5,466,330** | **100.00** | **821,361** | **100.00** | **8,206.3** | **51,885** | **62,807** |

Utt.% denotes each language's percentage of utterances within the corresponding collected or accepted set. †Profiles accepted in multiple languages are counted once per language; thus, 62,807 assignments correspond to 46k distinct accepted profiles in Table II. ⋆The number of unique *core reference prompts* in English is 4k. All remaining prompts constitute translated variants of this set.

## VII. Conclusion

The CROWS dataset demonstrates that multilingual speech can be collected at scale under incentive-driven conditions while remaining fully auditable through contributor-aware curation. Beyond releasing about 820,000 accepted utterances spanning roughly 8,200 hours of speech across 16 languages from nearly 46,000 contributors, we introduce a curation framework that exposes how incentive structures shape large-scale speech data. Our findings show that contributor-level behavioral patterns provide stronger evidence of human-perceived quality failures than isolated utterance-level characteristics, suggesting that future crowdsourced speech collections should model contributor behavior explicitly rather than treating recordings independently. By coupling transparent provenance with benchmark splits and quality metadata, CROWS provides a consent-friendly alternative to web-scraped speech corpora and a reproducible foundation for multilingual ASR, speaker-disjoint evaluation, and audio integrity research.

# Generative AI Use Disclosure

Generative AI tools were used in this study to assist with programming tasks and manuscript preparation. AI-based tools supported code development, debugging, figure generation and implementation refinement. They were also used to improve the clarity, grammar, and overall readability of the manuscript during the editing and polishing stages. All experimental design, methodological decisions, data analysis, and scientific interpretations were conducted and verified by the authors. The authors take full responsibility for the content and conclusions presented in this work.